\documentclass[aps,pre,twocolumn,superscriptaddress,amsmath,amssymb,longbibliography,floatfix]{revtex4-2}

\usepackage[utf8]{inputenc}
\usepackage{graphicx}
\usepackage{xcolor}
\usepackage{hyperref}

\newcommand{\afPUC}{Departamento de F\'{\i}sica, Pontif\'{\i}cia Universidade Cat\'olica do Rio de Janeiro, 22452-970 Rio de Janeiro, Rio de Janeiro, Brazil}
\newcommand{\afIFSC}{Instituto de F\'{\i}sica de S\~ao Carlos, Universidade de S\~ao Paulo, 13560-970 S\~ao Carlos, S\~ao Paulo, Brazil}

\begin{document}

\title{Free-lunch probabilities under linear and minimum-work protocols in an optical trap}

\author{Ariel Hertz}
\affiliation{\afPUC}
\author{Thalyta T. Martins}
\affiliation{\afIFSC}
\author{S\'ergio R. Muniz}
\affiliation{\afIFSC}
\author{Pedro V. Paraguass\'u}
\email{venturaskate@gmail.com}
\affiliation{\afPUC}

\begin{abstract}
Single trajectories of a driven small system can require less work than the free-energy difference, $w<\Delta F$. We measure the probability of these events, known as free lunches, for a silica microsphere in an optical trap of time-varying stiffness. We compare a linear ramp with the protocol of Schmiedl and Seifert that minimizes the mean work, in compression and expansion, for several durations and stiffness ratios. Free lunches occur in up to about 60\% of the compression trajectories and in at most about 30\% of the expansion trajectories, consistent with the Crooks relation, which forbids them from being the majority in both directions.  In this system the probability of free lunches is thus set mainly by the direction and amplitude of the driving, and only weakly by the protocol shape.
\end{abstract}

\maketitle

\section{Introduction}

In small systems the work done in a driven process is a random variable, and its statistics have been studied in detail experimentally~\cite{ciliberto2017experiments,gomez-solano_heat_2011,darabi2023stochastic,gomez2021work,imparato2008probability,joubaud2007fluctuation} and theoretically~\cite{paraguassu2021heatUNder,paraguassu_heat_2021-1,paraguassu_heat_2021,paraguassu_heat_2022,paraguassu_effects_2022,funo2018heat,chatterjee_exact_2010,chatterjee_single-molecule_2011,crisanti_heat_2017,fogedby_heat_2009,fogedby_heat_2020,ghosal_distribution_2016,rosinberg_heat_2016,saha_work_2014,speck2011work}, within the framework of stochastic thermodynamics~\cite{seifert2005entropy,peliti2021stochastic,sekimoto2010stochastic}. A colloidal particle in an optical trap whose stiffness is modulated in time, the ``breathing parabola''~\cite{speck2011work,tyagi2019entropy,batista1996space,chvosta2020statistics}, is a standard model for these studies: it is realized directly with optical tweezers~\cite{ashkin1986observation,gieseler2018levitated}, and its work statistics can be computed exactly~\cite{speck2011work,chvosta2020statistics,kwon2013work}.

The mean work obeys the second law, $\langle w\rangle\geq\Delta F$, but single realizations can have $w<\Delta F$. These events have been called free lunches~\cite{paraguassu2022probabilities,paraguassuARXIV}. The Jarzynski equality requires them to occur in every process in which $w$ is not equal to $\Delta F$ with probability one (Sec.~\ref{sec:model}), so the relevant question is how frequent they are. Their probability $\mathcal{P}(w<\Delta F)$ has been computed~\cite{paraguassu2022probabilities,salazar2021detailed,merhav2010statistical,kalyan2010note} and measured in a mechanical oscillator~\cite{barros2024probabilistic} and optical tweezers~\cite{liao2025second,albay2023gambling}. Liao \textit{et al.}~\cite{liao2025second} showed that for abrupt compression of a harmonic trap free lunches are the majority of trajectories when the stiffness ratio is below a threshold, that they are always a minority after an abrupt expansion, and measured both fractions for a cosine protocol. Protocols designed to maximize the probability of extracting work beyond the free-energy bound have also been proposed and implemented~\cite{cavina2016optimal,maillet2019optimal,barros2024probabilistic}.

Here we ask how the probability of free lunches depends on the protocol that does work on a system initially in equilibrium, and in particular whether the protocol that minimizes the mean work changes it. Optimal protocols are usually designed for mean quantities, such as the mean work~\cite{schmiedl2007optimal}, the entropy production of thermal shortcuts~\cite{pires2023optimal}, or the performance of Brownian engines~\cite{stable2020thermodynamics}. In slow driving the work distribution tends to a Gaussian whose variance is fixed by the mean dissipation~\cite{speck2011work,scandi2020quantum}. Within this Gaussian approximation the free-lunch probability is a decreasing function of the dissipation~\cite{kalyan2010note,miller2023finite}, so the minimum-dissipation protocol should give the most free lunches. Away from slow driving the work is not Gaussian, and minimizing the mean need not minimize the variance or higher cumulants~\cite{solon2018phase,naze2023optimal,martins2026benchmark}. Lahiri \textit{et al.}~\cite{lahiri2017generalized} found, for a nonequilibrium initial state and a generalized second law, that the Schmiedl--Seifert protocol can give a larger fraction of violating trajectories than the protocol that minimizes the mean entropy production. Our setting is different: the system starts in equilibrium and the event of interest is $w<\Delta F$, which in expansion means extracting more work than the second-law bound $|\Delta F|$. The measurements of Ref.~\cite{liao2025second} used a single protocol shape; here we compare two protocols that start in the same equilibrium state and end at the same value of the control parameter.

We measure free lunches in an optically trapped silica microsphere, comparing a linear ramp of the stiffness with the protocol of Schmiedl and Seifert that minimizes the mean work~\cite{schmiedl2007optimal}, in compression and expansion, and validate the measurements against simulations of the Langevin dynamics. The same experimental runs were used in Refs.~\cite{martins2026benchmark,martins2026tutorial} to compare the mean and variance of the work under both protocols and to test the Jarzynski and Crooks relations; the probability of free lunches was not quantified there. We find that the optimal protocol changes $\mathcal{P}(w<\Delta F)$ by at most a few percentage points, decreasing it in compression and increasing it in expansion, much less than reversing the direction or changing the amplitude. In compression the sign of the protocol effect is opposite to the Gaussian expectation, which we attribute to the reduction of the skewness of the work distribution.

\section{Model}
\label{sec:model}

In the overdamped regime the particle obeys
\begin{equation}
0 = -\gamma\dot{x}(t) - \lambda(t)x(t) + \eta(t),
\label{eq:langevin}
\end{equation}
where $\gamma=6\pi\eta R$ is the drag coefficient, being $\eta$ the medium viscosity and $R$ the particle radius, $\lambda(t)$ the trap stiffness, and $\eta(t)$ Gaussian white noise with $\langle\eta(t)\eta(t')\rangle = 2\gamma k_BT\delta(t-t')$. The work done on the particle due to a change in $\lambda$ during $t\in[0,\tau_P]$ is~\cite{sekimoto2010stochastic}
\begin{equation}
w[x] = \int_0^{\tau_P}\dot{\lambda}(t)\,\frac{x(t)^2}{2}\,dt.
\label{eq:work}
\end{equation}
Because $w$ is quadratic in the Gaussian process $x(t)$, its distribution is not Gaussian but a generalized $\chi^2$ distribution: it reduces to a $\chi^2$ (gamma) distribution for a single step of the stiffness and involves a modified Bessel function for two steps~\cite{chvosta2020statistics}.

\begin{figure}[t]
\centering
\includegraphics[width=\columnwidth]{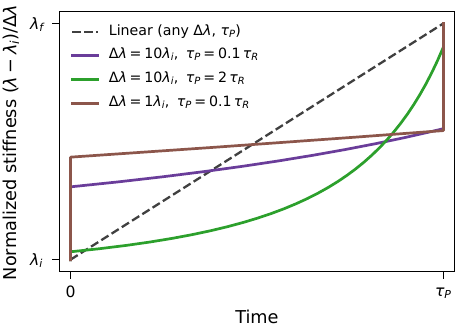}
\caption{Linear and optimal protocols for compression, shown as $(\lambda-\lambda_i)/\Delta\lambda$, for which the linear ramp (dashed) is the same for every amplitude and duration. The optimal protocol~\cite{schmiedl2007optimal} is shown for three sets of $\Delta\lambda$ and $\tau_P$; the jumps at $t=0$ and $t=\tau_P$ are part of it.}
\label{fig:protocols}
\end{figure}

We use a linear ramp,
\begin{equation}
\lambda_{\mathrm{lin}}(t) = \lambda_i + \Delta\lambda\,\frac{t}{\tau_P},
\nonumber
\end{equation}
with $\Delta\lambda=\lambda_f-\lambda_i$, and the protocol that minimizes the mean work~\cite{schmiedl2007optimal},
\begin{equation}
\lambda_{\mathrm{opt}}(t) = \frac{\lambda_i - c_2^*\gamma(1+c_2^*t)}{(1+c_2^*t)^2},
\nonumber
\end{equation}
with
\begin{equation}
c_2^* = \frac{-\gamma-\lambda_f\tau_P+\sqrt{\gamma^2+2\lambda_i\tau_P\gamma+\lambda_f\lambda_i\tau_P^2}}{\tau_P(2\gamma+\lambda_f\tau_P)}.
\nonumber
\end{equation}
The optimal protocol jumps at both ends (Fig.~\ref{fig:protocols}). The free-energy difference is
\begin{equation}
\Delta F = \frac{k_BT}{2}\ln\frac{\lambda_f}{\lambda_i},
\label{eq:dF}
\end{equation}
positive for compression and negative for expansion. The Jarzynski equality~\cite{jarzynski1997nonequilibrium}
\begin{equation}
\langle e^{-\beta w}\rangle = e^{-\beta\Delta F},
\label{eq:jarzynski}
\end{equation}
with $\beta=1/k_BT$, implies that free lunches must occur: if $w\geq\Delta F$ in every realization, then $\langle e^{-\beta w}\rangle\leq e^{-\beta\Delta F}$, with equality only if $w=\Delta F$ with probability one, that is, only for a reversible process. We measure
\begin{equation}
\mathcal{P}(w<\Delta F) = \int_{-\infty}^{\Delta F} P(w)\,dw.
\label{eq:PFL}
\end{equation}
For the monotonic protocols used here, $w\geq0$ in compression, so a free lunch means that less work was spent than $\Delta F$, not that work was extracted. In expansion, $\Delta F<0$ and a free lunch means that more work was extracted than $|\Delta F|$; this is the direction related to probabilistic work extraction~\cite{cavina2016optimal,maillet2019optimal}. For a Gaussian work distribution $\mathcal{P}(w<\Delta F)\leq 1/2$~\cite{paraguassu2022probabilities,paraguassuARXIV,streissnig2019apparent,yamano2018lower}.

\subsection{Quench and quasi-static limits, and a Crooks constraint}
\label{sec:limits}

We write $r=\lambda_f/\lambda_i>1$ and measure time in units of $\tau_R=\gamma/\lambda_i$. The following limits are known~\cite{liao2025second,kalyan2010note,paraguassu2022probabilities}; we collect them because they hold for any protocol.

\textit{Instantaneous quench.} When $\tau_P$ is much shorter than the shortest relaxation time of the trap, which is $\gamma/\lambda_f=\tau_R/r$ for the protocols used here, the particle does not move during the protocol and every protocol reduces to a jump of the stiffness, $w=\frac{1}{2}(\lambda_{\mathrm{end}}-\lambda_{\mathrm{start}})\,x_0^2$, with $\beta\lambda_{\mathrm{start}}x_0^2$ distributed as $\chi^2$ with one degree of freedom. This gives~\cite{liao2025second}
\begin{align}
\mathcal{P}_F^{(0)} &= \mathrm{erf}\sqrt{\frac{\ln r}{2(r-1)}}, \label{eq:quenchF}\\
\mathcal{P}_R^{(0)} &= \mathrm{erfc}\sqrt{\frac{r\ln r}{2(r-1)}}, \label{eq:quenchR}
\end{align}
for compression and expansion [Eqs.~(7) and (8) of Ref.~\cite{liao2025second}, where the fraction of violating events is defined with $T\Delta S=w-\Delta F$]. For $r=2$ these give 59.5\% and 23.9\%. Both decrease with $r$, and $\mathcal{P}_F^{(0)}$ crosses 1/2 at $r\simeq4.1$. These expressions describe an ideal limit that the experiment does not reach exactly: at our shortest duration, $\tau_P=0.1\,\tau_R$, the condition $\tau_P\ll\tau_R/r$ holds approximately for $r\approx2$ but not for $r\approx12$, and the jumps of the stiffness are smoothed by the modulator bandwidth. Nevertheless, we use them as analytical reference values, in particular for their trends with $r$ and with the direction, which can be compared with the data.

\textit{Quasi-static limit.} For $\tau_P\gg\tau_R$ the work distribution tends to a Gaussian with $\sigma_w^2=2k_BT(W-\Delta F)$~\cite{speck2011work}, where $W=\langle w\rangle$. In this Gaussian approximation $\mathcal{P}(w<\Delta F)=\frac{1}{2}\,\mathrm{erfc}\big(\sqrt{\beta(W-\Delta F)}/2\big)$~\cite{kalyan2010note,sahoo2011fluctuation,paraguassu2022probabilities}, which tends to $1/2$ in both directions and for every protocol.

\textit{Crooks constraint.} The Crooks relation $P_F(w)/P_R(-w)=e^{\beta(w-\Delta F)}$~\cite{crooks1999entropy} gives
\begin{align}
\mathcal{P}_R(w<-\Delta F) &= \int_{\Delta F}^{\infty}P_F(w)\,e^{-\beta(w-\Delta F)}\,dw \nonumber\\
&< 1-\mathcal{P}_F(w<\Delta F),
\label{eq:crooks}
\end{align}
so $\mathcal{P}_F+\mathcal{P}_R<1$, which follows from Eq.~(4) of Ref.~\cite{liao2025second}. Free lunches cannot be the majority in both directions: whenever $\mathcal{P}_F>1/2$, the expansion must give $\mathcal{P}_R<1/2$. Unlike the two limits, this constraint holds at every duration, so it is a prediction that the data can test directly (Sec.~\ref{sec:results}).

\textit{Origin of the asymmetry.} The Crooks constraint does not say which direction can hold the majority. The answer lies in the shape of the work distribution. As noted in Ref.~\cite{chvosta2020statistics}, the work is a quadratic form of Gaussian variables and can be written as a sum of squared independent standard normal variables with weights $\mu_k$, $w=\sum_k\mu_kZ_k^2$; their results for stepwise protocols imply that each increase of the stiffness contributes a positive weight and each decrease a negative one. In compression with a monotonic protocol all weights are positive: $w$ is bounded below by zero and has a long tail of large values, so that many trajectories cost little and a few cost much~\cite{liao2025second}. For the parameters of this work we checked numerically that the median of $w$ then lies below its mean. Since $\langle w\rangle\geq\Delta F$, only a distribution with the median below the mean can give $\mathcal{P}(w<\Delta F)>1/2$; for a symmetric distribution the probability cannot exceed $1/2$~\cite{barros2024probabilistic}. In expansion all weights are negative: the long tail points toward large extracted work, the median lies above the mean, and $\mathcal{P}_R<1/2$. In the quench limit the picture is explicit: a compression free lunch requires an initial position close to the trap center, the most probable region, whereas an expansion free lunch requires one far from it. If the work were Gaussian, the Crooks relation would give the same distribution of $w-\Delta F$ in both directions, and hence $\mathcal{P}_F=\mathcal{P}_R\leq1/2$~\cite{paraguassu2022probabilities,paraguassuARXIV}.

Since both limits are protocol independent, the protocol shape enters only through the way $\mathcal{P}$ moves between them.

\subsection{Simulations}
\label{sec:sim}

\begin{figure}[t]
\centering
\includegraphics[width=\columnwidth]{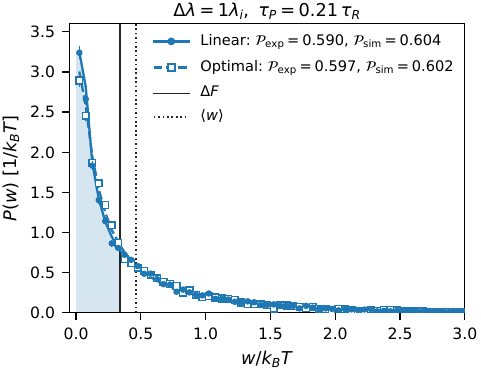}
\caption{Work distributions in compression for $\Delta\lambda=\lambda_i$ and $\tau_P=0.21\,\tau_R\approx2.5$~ms. Filled circles and solid line: linear protocol; open squares and dashed line: optimal protocol. Symbols: experiment, with error bars given by the square root of the number of counts in each bin; lines: simulation. Vertical solid line: $\Delta F$; dotted line: mean work; shaded area: $w<\Delta F$. The free-lunch probabilities of experiment and simulation are given in the legend. }
\label{fig:distributions}
\end{figure}

At intermediate durations we compute $\mathcal{P}(w<\Delta F)$ by simulating Eq.~\eqref{eq:langevin}. The protocol is divided into at least 600 steps of constant stiffness, within which the position is propagated with the exact Ornstein--Uhlenbeck transition probability. The work is accumulated as $w=\frac{1}{2}\sum_k x_k^2\,\Delta\lambda_k$, which includes the endpoint jumps of the optimal protocol. The simulations use the ideal protocol shapes; in the experiment the jumps are smoothed by the modulator bandwidth~\cite{martins2026benchmark}. Each point uses $2\times10^5$ realizations ($10^6$ in Fig.~\ref{fig:distributions}), giving a statistical uncertainty of about 0.001, and the two protocols are simulated with the same random numbers. We use the measured stiffness ratios and no adjustable parameter.

The code is available together with the data (see Data availability).

\section{Experimental setup}
\label{sec:setup}

A silica microsphere of diameter $2~\mu$m in water is held in the optical tweezers system as described in Refs.~\cite{martins2026benchmark,martins2026tutorial} at room temperature $T=293$~K. The trap is formed by a 1064~nm laser focused by a $63\times$, $\mathrm{NA}=1.32$ oil-immersion objective. The stiffness, proportional to the laser intensity, is modulated with acousto-optic deflectors driven by an arbitrary waveform generator, and the intensity is monitored with a photodetector. The position is recorded at 100~kHz with a quadrant photodetector collecting the light of a 785~nm probe laser~\cite{jones2015optical}.

For both protocols, each repetition consists of thermalization at $\lambda_i$ for a time longer than the relaxation time $\tau_{\mathrm{eq}}=20$~ms $>\tau_R\simeq12$~ms, followed by the forward protocol, then thermalization at $\lambda_f$, and finally the reverse protocol $\lambda_R(t)=\lambda_F(\tau_P-t)$. The cycle is repeated $N\simeq10^4$ times.

The protocols were applied at nominal amplitudes $\Delta\lambda/\lambda_i=1$, 3, and 10, with $\lambda_i\simeq1.5$~pN/$\mu$m, and nine durations logarithmically spaced between $0.1\,\tau_R$ and $2\,\tau_R$. An amplitude scan, $\Delta\lambda/\lambda_i=1,\dots,10$ at $\tau_P=0.145\,\tau_R$, was recorded with the same procedure. The work of each realization is computed by discretizing Eq.~\eqref{eq:work} with the measured trajectory and the stiffness $\lambda(t)$ computed from the photodetector reading.
Calibration details are given in Refs.~\cite{martins2026benchmark,martins2026tutorial}.

\section{Free lunches}
\label{sec:results}

Free lunches are a consequence of the statistical nature of the work done on the particle: since $w$ fluctuates from trajectory to trajectory, a fraction of the trajectories can have $w<\Delta F$ even though $\langle w\rangle\geq\Delta F$. This statistical behavior is exemplified in Fig.~\ref{fig:distributions}, which shows the measured and simulated work distributions for a compression. Both distributions are skewed, and it is this skewness that allows $\mathcal{P}(w<\Delta F)$ to exceed $1/2$~\cite{liao2025second,barros2024probabilistic}.

\subsection{Dependence on duration}

\begin{figure*}[t]
\centering
\includegraphics[width=\textwidth]{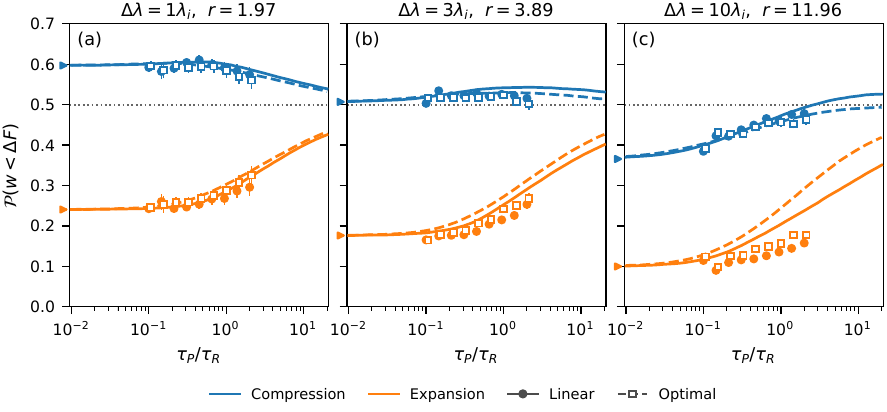}
\caption{$\mathcal{P}(w<\Delta F)$ versus $\tau_P/\tau_R$ for nominal amplitudes $\Delta\lambda/\lambda_i=$ (a) 1, (b) 3, and (c) 10, with measured ratios $r=1.97$, 3.89, and 11.96, with calibration uncertainties of $\pm0.06$, $\pm0.11$, and $\pm0.5$. Blue: compression; orange: expansion. Filled circles and solid lines: linear protocol; open squares and dashed lines: optimal protocol. Symbols: experiment; lines: simulations with the measured $r$ and no adjustable parameter. Optimal-protocol points are shifted horizontally by 6\% for clarity. Triangles on the left axes: quench limits, Eqs.~\eqref{eq:quenchF} and \eqref{eq:quenchR}; dotted line: $1/2$.
}
\label{fig:duration}
\end{figure*}

Figure~\ref{fig:duration} shows $\mathcal{P}(w<\Delta F)$ for both protocols and directions at three compression ratios. Each point uses $N\simeq10^4$ realizations. The error bars combine the statistical uncertainty of a fraction estimated from $N$ trajectories, $\sqrt{\mathcal{P}(1-\mathcal{P})/N}\approx0.5$ percentage points, with the change of $\mathcal{P}$ produced by shifting $\Delta F$ within its calibration uncertainty, which dominates
in most runs and is largest at the smallest amplitude, where the work distribution is narrowest. In compression the measured mean work agrees with the simulation within 7\%, and the Jarzynski estimator $-k_BT\ln\langle e^{-\beta w}\rangle$ reproduces $\Delta F$ within $0.05\,k_BT$.

\textit{Compression.} At the shortest duration the measured probabilities for $r\approx2$ and 4 fall on the quench limits of Eq.~\eqref{eq:quenchF}, marked by triangles on the left axes of Fig.~\ref{fig:duration}, within one percentage point. For $r\approx12$ the data and the simulations lie above the quench value, because this duration does not satisfy $\tau_P\ll\tau_R/r$. For $r\approx2$ the probability stays near 60\% over the whole range, so free lunches are the majority outcome, as anticipated in Ref.~\cite{liao2025second}. The dependence on duration changes with the amplitude: in Fig.~\ref{fig:duration}, $\mathcal{P}_F$ decreases with $\tau_P$ for $r\approx2$, is nearly flat for $r\approx4$, and increases for $r\approx12$. The limits of Sec.~\ref{sec:limits} explain this pattern: each curve starts near $\mathcal{P}_F^{(0)}(r)$ and tends to $1/2$, so its overall direction depends on whether $\mathcal{P}_F^{(0)}$ lies above or below $1/2$, and for $r\approx4$ it lies almost at $1/2$. Free lunches therefore do not simply become rarer as the process slows down. In the simulations, which extend beyond the measured range, the curves for $r\approx4$ move further above $1/2$ and the linear-protocol curve for $r\approx12$ crosses it, although all curves must return to $1/2$ in the quasi-static limit; a Gaussian work distribution would not allow values above $1/2$.

\textit{Expansion.} Free lunches are a minority at every amplitude and duration. Where compression free lunches are the majority, as for $r\approx2$ in Fig.~\ref{fig:duration}(a), this is required by Eq.~\eqref{eq:crooks}, and the sum $\mathcal{P}_F+\mathcal{P}_R$ stays well below one in all measurements. At the shortest duration the expansion data are again close to the quench limits for $r\approx2$ and 4 and above them for $r\approx12$. Since $\mathcal{P}_R^{(0)}<1/2$ and $\mathcal{P}_R\to1/2$ for slow driving, the probability grows toward $1/2$ as the process is made slower, and in the measured range it increases with the duration at all amplitudes.

\textit{Comparison with simulations.} In compression, experiment and simulation agree within two percentage points for $r\approx2$ and within three at the larger amplitudes. In expansion
they agree within 2.5 percentage points for $r\approx2$, but for $r\approx4$ and 12 the measured probabilities lie systematically below the simulations, by up to 4 and 11 percentage points, and the mean extracted work is smaller than predicted, by 5--9\% and 3--17\%, respectively. The deviation grows with $r$, that is, with the laser power at the start of the expansion, as expected from the systematic error of the position calibration at high power caused by radiation pressure~\cite{martins2026benchmark,martins2026tutorial}; we do not correct the data for it.
Expansion is also where the Jarzynski estimator converges worst: in the quench limit the second moment $\langle e^{-2\beta w}\rangle=\langle e^{(1-1/r)\chi^2}\rangle$ is infinite for $r\geq2$, so the estimator has infinite variance and is dominated by rare, large free lunches~\cite{jarzynski2006rare}. The reverse estimator recovers $\Delta F$ within
$0.11\,k_BT$ for $r\approx2$ and 4,
but for $r\approx12$ it lies 0.2--0.3\,$k_BT$ above $\Delta F$ in most runs, consistent with the calibration error discussed above, and single runs deviate by up to $0.6\,k_BT$. The free-lunch probability, which counts trajectories, is not affected by this problem.

\subsection{Dependence on the protocol}

\begin{figure*}[t]
\centering
\includegraphics[width=\textwidth]{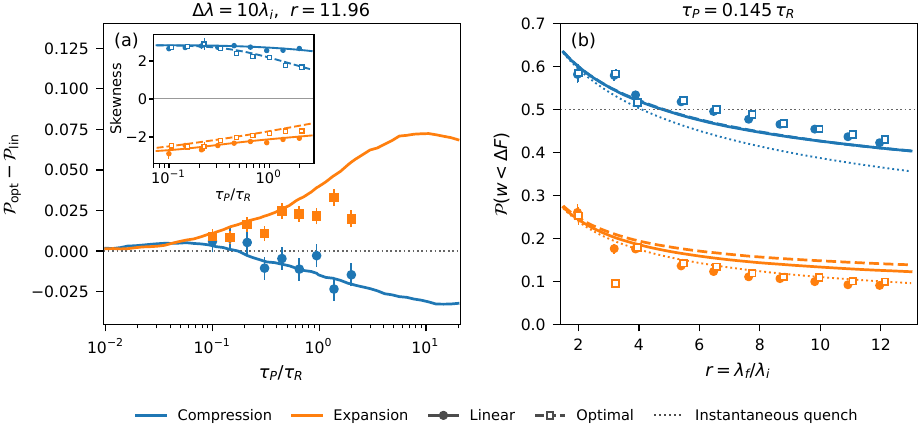}
    \caption{(a) $\mathcal{P}_{\mathrm{opt}}-\mathcal{P}_{\mathrm{lin}}$ versus $\tau_P/\tau_R$ for compression (blue) and expansion (orange) at $\Delta\lambda=10\lambda_i$ ($r\approx12$). Points: experiment, with the statistical standard error of the difference (the calibration uncertainty of $\Delta F$ is common to both protocols and largely cancels); lines: simulation (noise $\approx0.001$). Inset: skewness of $w$ for the same runs; symbols: experiment, with bootstrap errors; lines: model of Sec.~\ref{sec:model}; symbols and line styles as in Fig.~\ref{fig:duration}. (b) $\mathcal{P}(w<\Delta F)$ versus the measured $r=\lambda_f/\lambda_i$ at $\tau_P=0.145\,\tau_R$; symbols and lines as in Fig.~\ref{fig:duration}. Dotted lines: quench limits, Eqs.~\eqref{eq:quenchF} and \eqref{eq:quenchR}.
    The optimal-expansion point at $r\approx3.2$ is an outlier of a single run.}
\label{fig:shape}
\end{figure*}

In Fig.~\ref{fig:duration} the linear and optimal data nearly overlap at every amplitude and in both directions. Figure~\ref{fig:shape}(a) shows their difference at $r\approx12$. It vanishes at short durations, where both protocols approach the same quench, and grows to a few percentage points at the longer durations, with opposite signs in the two directions: compared with the linear protocol, the optimal protocol gives fewer free lunches in compression and more in expansion. In expansion
the measured differences are positive, as in the simulations, and follow the simulated curve up to $\tau_P\approx0.5\,\tau_R$; at longer durations they stay at 2--3 percentage points, whereas the simulated difference reaches 5.5 at $\tau_P=2\,\tau_R$, consistent with the lower expansion probabilities measured at this amplitude. In compression the measured differences are mostly negative, as in the simulations, but comparable to their error bars, so the sign in this direction rests mainly on the simulations.

The sign in compression is opposite to what Gaussian work statistics would give. The optimal protocol reduces the work variance~\cite{martins2026benchmark}, but it also brings the mean closer to $\Delta F$: at $r\approx12$ and $\tau_P=2\,\tau_R$, the model of Sec.~\ref{sec:model} gives $(W-\Delta F)/\sigma_w=0.33$ for the linear and 0.29 for the optimal protocol in compression, and 0.45 and 0.34 in expansion. A Gaussian distribution with the same mean and variance would therefore have more free lunches under the optimal protocol in both directions. The Gaussian picture leaves out the skewness, which the optimal protocol reduces in magnitude, as shown in the inset of Fig.~\ref{fig:shape}(a): for the same parameters, the model gives a reduction from 2.6 to 1.7 in compression and from $-2.0$ to $-1.4$ in expansion, and the data from 2.7 to 1.7 and from $-2.1$ to $-1.7$. Over the five longest durations the measured change of the skewness, $-0.59\pm0.07$ in compression and $+0.38\pm0.05$ in expansion, agrees with the model, $-0.50$ and $+0.42$. 
 In compression the skewness is positive and places weight below $\Delta F$ (Sec.~\ref{sec:limits}); reducing it removes part of this weight, and this outweighs the Gaussian gain. In expansion the skewness is negative, and reducing it adds to the gain.

\subsection{Dependence on the amplitude}

Figure~\ref{fig:shape}(b) shows $\mathcal{P}(w<\Delta F)$ versus $r$ at $\tau_P=0.145\,\tau_R$. Increasing the amplitude makes free lunches less frequent in both directions, and the data follow the trend of the quench limits (dotted lines). The quench limit explains why. In compression, the work $\frac{1}{2}\Delta\lambda\,x_0^2$ grows linearly with $\Delta\lambda$ while $\Delta F$ grows only logarithmically, so fewer initial positions give $w<\Delta F$. In expansion a free lunch needs an extracted work above $\frac{k_BT}{2}\ln r$, and thus an initial position farther out in the tail of the equilibrium distribution as $r$ grows. As in Fig.~\ref{fig:duration}, the expansion data
lie below the simulations, by 3--4 percentage points for $r\gtrsim5$, and the two protocols give nearly the same values.

\section{Discussion}
\label{sec:discussion}

\textit{Comparison with Ref.~\cite{liao2025second}.} Liao \textit{et al.} measured the fraction of trajectories with negative entropy production, which coincides with $\mathcal{P}(w<\Delta F)$, for a polystyrene particle in an optical feedback trap driven by a cosine protocol at $r=3$, with durations from $0.03\,\tau_R$ to $200\,\tau_R$. Where the two experiments overlap, our results agree with theirs: free lunches are the majority in compression at small $r$ and a minority in expansion, and both fractions approach the quench limits at short durations. Their simulations at $r=3$ also show the compression majority persisting at $\tau_P=10\,\tau_R$, as in the slow approach to $1/2$ of our simulated curves. The experiments differ in what is varied. They scan the duration over almost four decades with one protocol shape and one amplitude. We cover a narrower range of durations, but compare two protocols at three amplitudes and scan the amplitude at a fixed duration. In this way we measure the dependence of both probabilities on $r$, which they studied in simulations, and observe that the dependence on duration changes with $r$ while the protocol shape matters little. The interpretations are compatible: Ref.~\cite{liao2025second} relates the asymmetry between compression and expansion to the larger work fluctuations in compression, and we relate it to the sign of the skewness (Sec.~\ref{sec:limits}); both follow from the positive, long-tailed work distribution in compression.

\textit{Protocols designed for free lunches.} Protocols built to maximize the probability of extracting work beyond $|\Delta F|$ reach 65\% in a single-electron transistor~\cite{maillet2019optimal} and about 95\% in an underdamped oscillator in a double-well potential~\cite{barros2024probabilistic}, following Cavina \textit{et al.}~\cite{cavina2016optimal}. These protocols use fast changes of the control parameter to shape the work distribution around $\Delta F$, and do not minimize the mean work. Together with our results, this suggests that a large change of the free-lunch probability requires shaping the work distribution near $\Delta F$, rather than reducing the mean work.

\textit{Use of free lunches.} As pointed out in Ref.~\cite{barros2024probabilistic}, a free lunch changes the free energy of the system at a work cost below $\Delta F$, and this free energy remains available afterwards. Since the mean work still obeys the second law, using it requires selecting the favorable trajectories, for instance with a demon, whose own energetic cost need not be paid at the place or moment of the transformation, as already mentioned in Ref.~\cite{barros2024probabilistic}. Another option is to stop the process when the accumulated work crosses a threshold~\cite{albay2023gambling,neri2020second,manzano2021thermodynamics,albay2024gambling}. In compression at small amplitude the favorable trajectories are the majority. We did not analyze stopping strategies, which depend on the full time course of $w(t)$ and may therefore depend on the protocol.

\section{Conclusion}
\label{sec:conclusion}

We measured the probability of free lunches for an optically trapped microsphere under a linear ramp and under the protocol that minimizes the mean work, in compression and expansion. The choice of protocol changes this probability by a few percentage points at most, much less than reversing the direction or changing the amplitude. The data show the asymmetry required by the Crooks relation, with compression free lunches in the majority at small amplitude and expansion ones in the minority throughout. The measured probabilities approach the analytical quench limits at short durations and agree with simulations without adjustable parameters over the measured range,
except in expansion at large amplitude, where they lie up to 11 percentage points below, as expected from the position-calibration error at high laser power. In compression the optimal protocol gives fewer free lunches than the linear ramp, the opposite of what Gaussian statistics with the same mean and variance would give; we attribute this to the reduction of the skewness of the work distribution.

Natural extensions are the underdamped regime, where inertia adds a second time scale~\cite{paraguassu2021heatUNder,rosinberg_heat_2016} and which can be studied with levitated particles~\cite{gieseler2018levitated,paraguassuARXIV}, and non-harmonic potentials, such as the bistable optical traps of Ref.~\cite{fonseca2024tailoring}, where the work statistics and the optimal protocols are different.

\section*{Data availability}

The work of every recorded trajectory, the stiffness calibration of each run, the simulation code, and the notebooks that produce all figures and numbers of this paper are openly available on Zenodo at \url{https://doi.org/10.5281/zenodo.24961934}. The position time series are available from the corresponding author upon reasonable request.

\section*{Acknowledgements}

P.V.P. acknowledges Luis B. Píres, Luca Abrah\~ao for discussions and funding from the Funda\c{c}\~ao de Amparo \`a Pesquisa do Estado do Rio de Janeiro (FAPERJ Process SEI-260003/000174/2024). A.H. acknowledges the Funda\c{c}\~ao de Amparo \`a Pesquisa do Estado de S\~ao Paulo (FAPESP Process 2024/07739-6). T.T.M. acknowledges support from the Funda\c{c}\~ao Coordena\c{c}\~ao de Aperfei\c{c}oamento de Pessoal de N\'{\i}vel Superior for PROEX (Programa de Excel\^encia Acad\^emica, 88887.370240/2019-00) and CAPES-PRINT (Programa Institucional de Internacionaliza\c{c}\~ao, 88887.716077/2022-00). S.R.M. acknowledges support from FAPESP (Funda\c{c}\~ao de Amparo \`a Pesquisa do Estado de S\~ao Paulo), Grants No. 2019/27471-0 and No. 2013/07276-1. Claude Opus 5.5 was used for literature review, data analysis, coding, and grammar review. The authors take full responsibility for the content of this work.

\section*{Author contributions}

A.H. performed the simulations, processed the experimental data, and contributed to the writing. T.T.M. conducted the experiments, performed the raw data analysis, and wrote the experimental section. S.R.M. supervised the experiment and revised the manuscript. P.V.P. conceived the idea, developed the theory, supervised the simulations and data analysis, and finalized the manuscript. 

\bibliography{name}

\end{document}